\documentclass[twocolumn,english,superscriptaddress,natbib,amsmath,amssymb,floatfix,nofootinbib]{revtex4-2}
\ifdefined\pdfminorversion
\fi
\usepackage[colorlinks=true,citecolor=blue,linkcolor=magenta]{hyperref}
\usepackage{xcolor}
\usepackage{amsmath}
\usepackage{amsfonts}
\usepackage{stmaryrd}
\usepackage{amssymb}
\usepackage{graphicx}
\usepackage{dcolumn}
\usepackage{multirow}
\usepackage{bm}
\usepackage{siunitx}
\usepackage{xurl}
\usepackage[version=4]{mhchem}
\usepackage{chemformula}
\usepackage{float}
\usepackage[english]{babel}
\usepackage{url}
\usepackage{soul}
\usepackage{changes}
\DeclareSIUnit \dbc {dBc}

\newcommand{\epflaff}{\affiliation{Institute of Physics, Swiss Federal Institute of Technology Lausanne (EPFL), CH-1015 Lausanne, Switzerland}
    \affiliation{Institute of Electrical and Micro Engineering, Swiss Federal Institute of Technology Lausanne (EPFL), CH-1015 Lausanne, Switzerland}}
\newcommand{\edwatecaff}{\affiliation{EDWATEC SA, CH-1015 Lausanne, Switzerland}}
\newcommand{\hzdraff}{\affiliation{Helmholtz-Zentrum Dresden-Rossendorf (HZDR), 01328 Dresden, Germany}}
\newcommand{\cofirst}{\textsuperscript{\textdaggerdbl}}
\newcommand\blfootnote[1]{%
    \begingroup
    \renewcommand\thefootnote{}\footnote{#1}%
    \addtocounter{footnote}{-1}%
    \endgroup
}

\begin{document}

\setlength{\parskip}{6pt}

\title{Self-similar Pulse Amplification in Photonic Integrated Circuits}

\author{Xuan Yang\cofirst}\epflaff
\author{Zheru Qiu\cofirst}\epflaff
\author{Xurong Li\cofirst}\epflaff
\author{Yichi Zhang}\epflaff
\author{Jiale Sun}\epflaff
\author{Xinru Ji}\epflaff
\author{Zihan Li}\epflaff
\author{Nikolai Kuznetsov}\epflaff
\author{Grigorii Likhachev}\edwatecaff
\author{Jiachen Cai}\epflaff
\author{Yanwu Liu}\epflaff
\author{Sachin Verlekar}\edwatecaff
\author{Ulrich Kentsch}\hzdraff
\author{Tobias J. Kippenberg}
\email[]{tobias.kippenberg@epfl.ch}
\epflaff

\maketitle
\blfootnote{\hspace{-0.8em}\cofirst~These authors contributed equally.}

\noindent\textbf{High-energy femtosecond pulses enable applications including nonlinear frequency conversion~\cite{dudleySupercontinuumGenerationPhotonic2006,manzoniDesignCriteriaUltrafast2016}, multiphoton imaging~\cite{zipfelNonlinearMagicMultiphoton2003,xuRecentAdvancesFibre2013} and materials processing~\cite{sugiokaUltrafastLasersReliable2014}.
Emerging integrated doped-waveguide amplifiers~\cite{liuPhotonicIntegratedCircuit2022,gaafarFemtosecondPulseAmplification2024,zengIntegratedYtterbiumGain2026a,yangTitaniumSapphireoninsulatorIntegrated2024a} bring femtosecond pulses to compact and scalable platforms at the nanojoule level.
However, the Kerr nonlinearity of integrated waveguides is orders of magnitude stronger than in optical fibers, distorting pulses at this energy level even with chirped-pulse amplification and large-mode-area waveguides~\cite{zengIntegratedYtterbiumGain2026a}.
Here we exploit this nonlinearity instead, demonstrating self-similar pulse amplification in erbium-doped silicon nitride waveguides.
Gain, normal dispersion and Kerr nonlinearity jointly amplify and reshape low-energy picosecond seeds into linearly chirped parabolic pulses that are compressible to femtosecond durations~\cite{andersonWavebreakingfreePulsesNonlinearoptical1993,fermannSelfSimilarPropagationAmplification2000,kruglovSelfsimilarPropagationHighpower2000,dudleySelfsimilarityUltrafastNonlinear2007}.
Notably, seeds with various shapes and durations converge toward a common parabolic pulse.
The integrated self-similar amplifier delivers 1.19~W of average power and 65~nJ of pulse energy.
These pulses support linear compression to 92~fs with a peak power of 352~kW.
Combining the amplifier with a low-energy mode-locked laser on the same platform yields an integrated master-oscillator power amplifier that drives 1.5-octave supercontinuum generation and terahertz time-domain spectroscopy.
With a fiber-laser seed, we also detect an $f$--$2f$ beat note.
Our results thus offer a scalable route to integrated high-energy femtosecond sources and self-referenced frequency combs.
}

\section{Introduction}
Self-similarity is widespread in nature, characterized by invariance under spatial or temporal rescaling~\cite{barenblattScalingSelfSimilarityIntermediate1996}.
It appears in various geometrical structures and dynamical processes ranging from the coastline of Britain~\cite{mandelbrotFractalGeometryNature1982} to blast waves from nuclear explosions~\cite{taylorFormationBlastWave1950,taylorFormationBlastWave1950b} and universal dynamics in quantum gases~\cite{erneUniversalDynamicsIsolated2018,pruferObservationUniversalDynamics2018}.
The underlying rescaling invariance provides a basis for analyzing self-similar behavior through dimensional analysis and symmetry reduction~\cite{olverApplicationsLieGroups1986,barenblattScalingSelfSimilarityIntermediate1996}.
In nonlinear optics, self-similarity reveals universal spatial profiles and dynamical scaling laws in nonlinear wave propagation~\cite{mollSelfSimilarOpticalWave2003,menyukSelfsimilarityTransientStimulated1992,nazarkinDirectObservationSelfSimilarity2010}.
In particular, Fermann et al.\ demonstrated in theory and experiment that optical pulses in a normally dispersive fiber amplifier evolve toward a linearly chirped parabolic pulse that propagates self-similarly~\cite{fermannSelfSimilarPropagationAmplification2000}.
Such pulses are known as similaritons~\cite{kruglovSelfsimilarPropagationHighpower2000,dudleySelfsimilarityUltrafastNonlinear2007}.

Self-similar pulse amplification (SPA) in optical fibers exploits the interplay of normal dispersion, Kerr nonlinearity and gain to generate similaritons.
They act as nonlinear attractors, allowing different initial pulse profiles to approach a common asymptotic form determined by the input energy and amplifier parameters~\cite{dudleySelfsimilarityUltrafastNonlinear2007, finotParabolicPulseEvolution2006}.
Beyond its physical interest, SPA uses the nonlinearity to achieve wave-breaking-free amplification of ultrafast pulses, whereas conventional chirped-pulse amplification (CPA) stretches pulses before amplification to limit nonlinear phase accumulation~\cite{stricklandCompressionAmplifiedChirped1985}.
The spectral broadening and linear chirp of similaritons allow dispersive compression to durations much shorter than that of the seed, and similariton fiber amplifiers have delivered tens-of-femtosecond pulses with megawatt peak powers and microjoule energies~\cite{limpertHighpowerFemtosecondYbdoped2002a,liuGeneration33Fs2016,wuSub40FsPulses2026}.

In photonic integrated circuits (PICs), however, ultrafast sources~\cite{kippenbergDissipativeKerrSolitons2018,gaetaPhotonicchipbasedFrequencyCombs2019a,yuIntegratedFemtosecondPulse2022a,moskalenkoRecordBandwidthSubpicosecond2014a,lu312fsPulseGeneration2008,yadavEdgeEmittingModelocked2023,guoUltrafastModelockedLaser2023,hermansHighpulseenergyIIIVonsiliconnitrideModelocked2021,hyunilbyunIntegratedLowJitter400MHz2009,qiuHighpulseenergyIntegratedModelocked2026,liFullyIntegratedDispersionmanaged2026} remain at nanojoule-level pulse energies and ten-kilowatt-level peak powers, limiting their use in applications such as multiphoton microscopy and materials processing~\cite{xuRecentAdvancesFibre2013,hortonVivoThreephotonMicroscopy2013,charanFiberbasedTunableRepetition2018,sugiokaUltrafastLasersReliable2014}.
To limit the Kerr nonlinearity, which is two to three orders of magnitude stronger in integrated waveguides than in optical fibers, thulium- and ytterbium-doped alumina amplifiers use large-mode-area waveguides and CPA~\cite{gaafarFemtosecondPulseAmplification2024,zengIntegratedYtterbiumGain2026a}.
Even so, nonlinear distortion broadens the dechirped pulses already at single-digit nanojoule energies~\cite{zengIntegratedYtterbiumGain2026a}.
Reaching tens of nanojoules with low distortion would require pulse pre-stretching with nanosecond group delays across a wide bandwidth, which is challenging to realize on a chip~\cite{liLargeGroupDelay2023,gengMeterlongBroadbandChirped2026}.
SPA offers an alternative by utilizing the Kerr nonlinearity instead of avoiding it, as proposed in prior amplifier works~\cite{gaafarFemtosecondPulseAmplification2024,zengIntegratedYtterbiumGain2026a}.
It needs no stretcher, and its output pulses are only picoseconds long, so that a small group delay suffices for compression.
While numerical studies have explored similariton generation in passive PICs~\cite{lavdasGenerationParabolicSimilaritons2013,meiComprehensiveAnalysisPassive2017,yuanMidinfraredSelfsimilarCompression2017,meiSelfSimilarPropagationCompression2019} and amplification in erbium-doped integrated waveguides~\cite{qiuHighpulseenergyIntegratedModelocked2026}, similaritons have not yet been observed experimentally in PICs.

Here we report the first experimental realization of similariton generation and amplification in PICs using normally dispersive erbium-doped silicon nitride waveguide amplifiers (EDWAs).
Low-energy picosecond seeds evolve into linearly chirped parabolic pulses, with convergence across different input shapes and durations demonstrating the nonlinear attractor.
The self-similar amplifier delivers 1.19~W of average power at a repetition rate of 100~MHz and a pulse energy of 65~nJ at 2.2~MHz.
These pulses are linearly compressible to 92~fs with a peak power of 352~kW.
This pulse energy and peak power exceed those of state-of-the-art integrated femtosecond sources by more than an order of magnitude~\cite{gaafarFemtosecondPulseAmplification2024,zengIntegratedYtterbiumGain2026a,qiuHighpulseenergyIntegratedModelocked2026}.
We further combine the self-similar amplifier with an erbium-doped waveguide mode-locked laser (EDW-MLL) on the same platform to realize an integrated master-oscillator power-amplifier (MOPA) system that drives octave-spanning supercontinuum generation (SCG) and terahertz time-domain spectroscopy (THz-TDS).
The amplifier also boosts and spectrally broadens the pulses of a low-energy fiber laser, from which we detect an $f$--$2f$ beat note with a signal-to-noise ratio (SNR) of 25~dB, a step toward self-referencing in PICs.

\section{Principle of self-similar amplifiers}

\begin{figure*}[t]
    \centering
    \includegraphics[width=\linewidth]{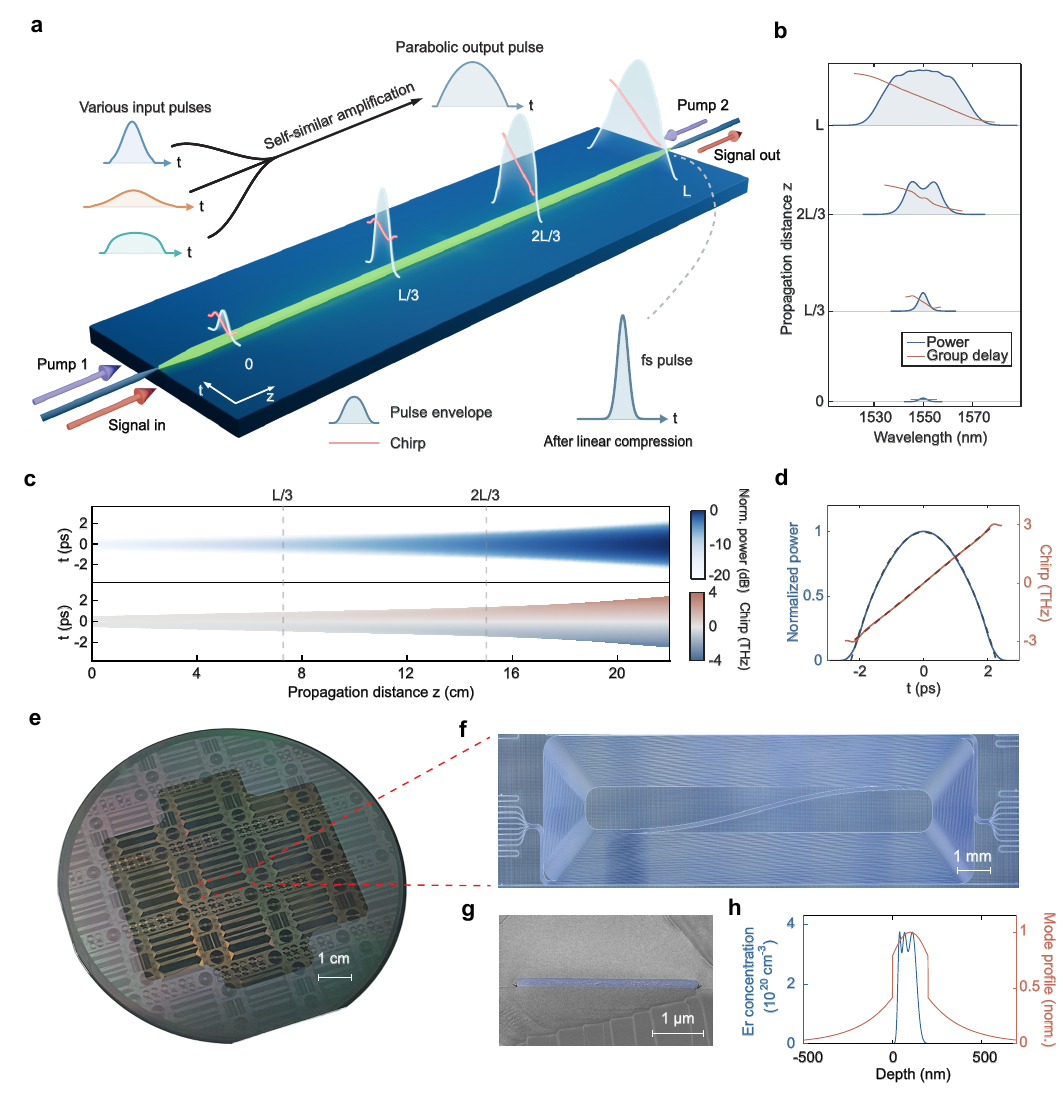}
    \caption{
        \textbf{Principle and fabrication of photonic integrated self-similar amplifiers.}
        \textbf{a,} Schematic of SPA in a bidirectionally pumped EDWA. Input pulses of various shapes evolve toward a linearly chirped parabolic pulse, which is then linearly compressed to femtosecond duration.
        \textbf{b,} Simulated spectral power and group delay at propagation distances $z=0$, $L/3$, $2L/3$ and $L$ for a 10-pJ, 0.9-ps Gaussian input pulse in an EDWA of length $L=22$~cm.
        \textbf{c,} Simulated evolution of temporal power (top) and chirp (bottom) along the waveguide.
        \textbf{d,} Simulated output temporal power and chirp (solid lines), with parabolic and linear fits (dashed lines).
        \textbf{e,} Photograph of the fabricated 4-inch wafer.
        \textbf{f,} Optical micrograph of a bundle of eight spiral EDWAs.
        \textbf{g,} False-color scanning electron micrograph of the waveguide cross-section, with the silicon nitride core highlighted in blue.
        \textbf{h,} Calculated erbium concentration (left axis) and normalized profile of the fundamental TE mode at 1550~nm (right axis) versus depth from the top surface of the silicon nitride core.
    }
    \label{fig1}
\end{figure*}

Figure~\ref{fig1}a illustrates SPA in a normally dispersive EDWA.
The combined action of gain, normal dispersion and Kerr nonlinearity drives the pulse toward a parabolic intensity profile with a linear frequency chirp.
Once this regime is established, further amplification broadens the pulse in both time and frequency while preserving its normalized shape.
The resulting chirp enables dispersive compression to femtosecond durations close to the Fourier-transform limit (FTL).

To describe the underlying dynamics, we consider an idealized model with constant gain and neglect higher-order dispersion.
The field envelope $A(z,t)$ obeys the nonlinear Schr\"odinger equation (NLSE) with gain,
\begin{equation}
    i\frac{\partial A}{\partial z}
    = \frac{\beta_2}{2}\frac{\partial^2 A}{\partial t^2}
    - \gamma |A|^2 A + i\frac{g}{2}A,
    \label{eq:nlse_gain}
\end{equation}
where $z$ is the propagation distance, $t$ is the retarded time and $|A|^2$ is the optical power.
The coefficients $g$, $\beta_2$ and $\gamma$ describe power gain, group-velocity dispersion (GVD) and Kerr nonlinearity, respectively.
For normal dispersion ($\beta_2>0$), the asymptotic pulse takes the form~\cite{fermannSelfSimilarPropagationAmplification2000}
\begin{equation}
    \begin{aligned}
        A(z,t) ={}& A_0\exp\!\left(\frac{gz}{3}\right)\sqrt{1-\left[t/T_0(z)\right]^2}\,\\
                  &\times\exp\!\left[i\phi(z,t)\right],\quad |t|\leq T_0(z),
    \end{aligned}
    \label{eq:similariton_envelope}
\end{equation}
with
\begin{equation}
    \phi(z,t)=\phi_0(z)-\frac{g}{6\beta_2}t^2.
    \label{eq:similariton_phase}
\end{equation}
Here, $A_0\exp(gz/3)$ is the peak field amplitude, $T_0(z)$ is the temporal width parameter and $\phi_0(z)$ is a time-independent phase (Supplementary Information S1).
The quadratic temporal phase yields a linear chirp, $\delta\omega=-\partial_t\phi=gt/(3\beta_2)$.
The chirp slope depends neither on the propagation distance nor on the input pulse.
In the strongly chirped regime, the spectral group delay is also approximately linear in frequency.
For given amplifier parameters, the asymptotic pulse is determined by the input energy alone, so pulses with different initial shapes approach the same form~\cite{fermannSelfSimilarPropagationAmplification2000}.

In a real EDWA the gain varies along the waveguide and has a finite bandwidth.
We therefore simulate pulse propagation in an EDWA of length $L=22$~cm by coupling the NLSE to erbium-ion rate equations (Supplementary Information S2).
A weak, picosecond Gaussian pulse is launched into the amplifier.
As the pulse gains energy, self-phase modulation (SPM) first broadens the spectrum and distorts the spectral phase (see $z=2L/3$ in Fig.~\ref{fig1}b).
With further propagation, the pulse approaches the self-similar form while broadening in time and frequency (Fig.~\ref{fig1}b,c).
At the output, the temporal power and chirp agree well with parabolic and linear fits, respectively (Fig.~\ref{fig1}d).
The spectral group delay also becomes approximately linear across the amplified spectrum (Fig.~\ref{fig1}b).

\section{Observation of self-similar pulse amplification}

\begin{figure*}[t]
    \centering
    \includegraphics[width=\linewidth]{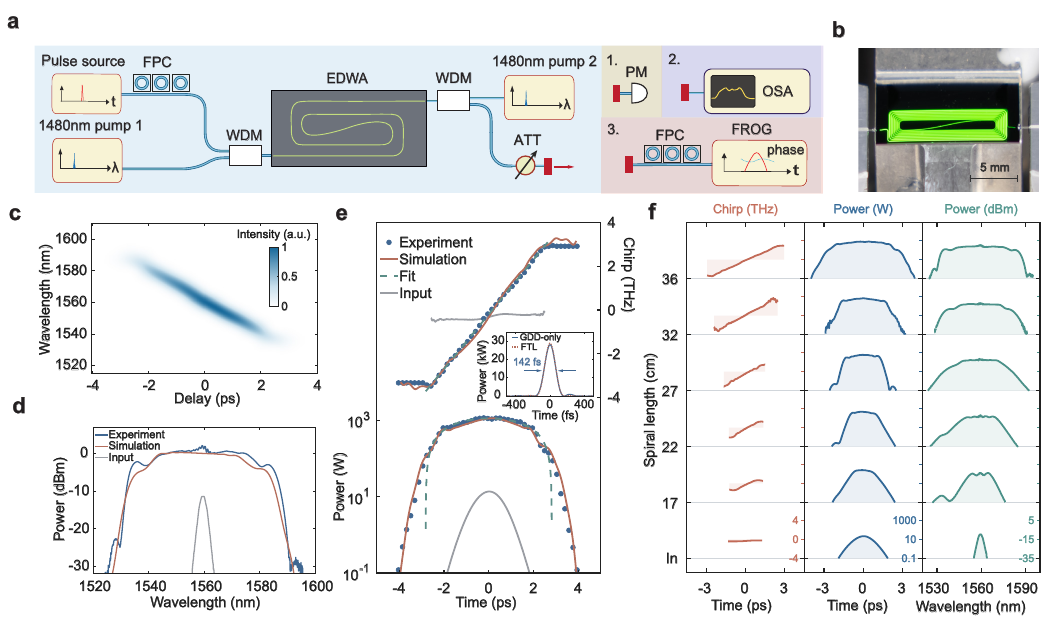}
        \caption{
        \textbf{Observation of self-similar pulse amplification in photonic integrated EDWAs.}
        \textbf{a,} Experimental setup. The output is characterized by a PM, an OSA and the FROG setup. FPC, fiber polarization controller; WDM, wavelength-division multiplexer; ATT, attenuator; PM, power meter; OSA, optical spectrum analyzer.
        \textbf{b,} Photograph of a pumped EDWA.
        \textbf{c,} Spectrogram calculated from the FROG-retrieved output field of a 36-cm EDWA.
        \textbf{d,} Measured input and output spectra and simulated output spectrum.
        \textbf{e,} FROG-retrieved and simulated output chirp (top) and temporal power (bottom), with the input pulse in gray. Dashed curves show a linear fit to the chirp and a parabolic fit to the temporal power. The inset shows the retrieved output pulse after GDD-only compression (142~fs) and its FTL pulse (139~fs).
        \textbf{f,} Retrieved chirp (left), temporal power (center) and measured spectra (right) for the input pulse (bottom row) and for the outputs of separate EDWAs of lengths 17, 22, 27, 32 and 36~cm under fixed pump and input conditions. All rows share the scales labeled in the bottom row.
    }
    \label{fig2}
\end{figure*}

The EDWAs are fabricated at wafer scale on a 200-nm-thick silicon nitride platform by waveguide patterning, selective erbium-ion implantation, annealing and silica cladding deposition~\cite{liuPhotonicIntegratedCircuit2022} (Methods).
Figure~\ref{fig1}e,f shows the fabricated wafer and a bundle of eight individual waveguides.
Each waveguide has a cross-section of $3.5~\mu\mathrm{m}\times0.2~\mu\mathrm{m}$ (Fig.~\ref{fig1}g), and the overlap between the optical mode and the erbium ions is 30\% (Fig.~\ref{fig1}h).

Seed pulses from a 100-MHz erbium-doped fiber mode-locked laser pass through a programmable pulse shaper and are injected into the bidirectionally pumped EDWA (Fig.~\ref{fig2}a,b, Methods).
We retrieve the pulse intensity and phase using second-harmonic-generation frequency-resolved optical gating (SHG-FROG).
Unless otherwise stated, powers and pulse energies refer to on-chip values, and pulse durations and spectral widths denote intensity full widths at half maximum.

A Gaussian input develops an approximately parabolic intensity profile and linear chirp during amplification (Fig.~\ref{fig2}c--e).
The input has an energy of 19.3~pJ, a duration of 1.31~ps and an FTL duration of 1.07~ps.
Amplification in a 36-cm EDWA with a total pump power of 1.02~W raises the energy to 4.27~nJ and the average power to 427~mW, giving 23.5~dB of net gain.
The spectrum broadens 12.3-fold, from 2.73 to 33.6~nm, as the pulse stretches to 4.11~ps, giving a time-bandwidth product of 17.0.
The peak power increases from 13.7~W at the input to 1.18~kW at the output.

The linear chirp enables compression through quadratic spectral-phase compensation alone.
Numerically applying only a group-delay dispersion (GDD) of $-0.128~\mathrm{ps^2}$ to the retrieved field shortens the pulse to 142~fs, close to its 139-fs FTL duration (Fig.~\ref{fig2}e inset).
The compressed pulse reaches a peak power of 28.2~kW, 97\% of that of its FTL pulse.
Together, SPA and linear compression yield a 7.7-fold reduction in FTL pulse duration and an approximately 2,000-fold increase in peak power relative to the injected pulse.

Comparing outputs from EDWAs of different lengths reveals the pulse evolution (Fig.~\ref{fig2}f).
Under fixed pump and input pulse conditions, the spectral width grows from 15.2 to 33.6~nm and the duration from 1.59 to 4.11~ps between 17 and 36~cm.
From 22~cm on, the output pulses have parabolic intensity profiles and linear chirps.
The chirp slope stays around 1.6~THz\,ps$^{-1}$ between 22 and 32~cm, consistent with the length-independent slope of the ideal constant-gain solution (Eq.~\ref{eq:similariton_phase}), while it drops to 1.2~THz\,ps$^{-1}$ at 36~cm due to gain saturation.

\section{Nonlinear attractor of self-similar amplifiers}

\begin{figure*}[t]
    \centering
    \includegraphics[width=\linewidth]{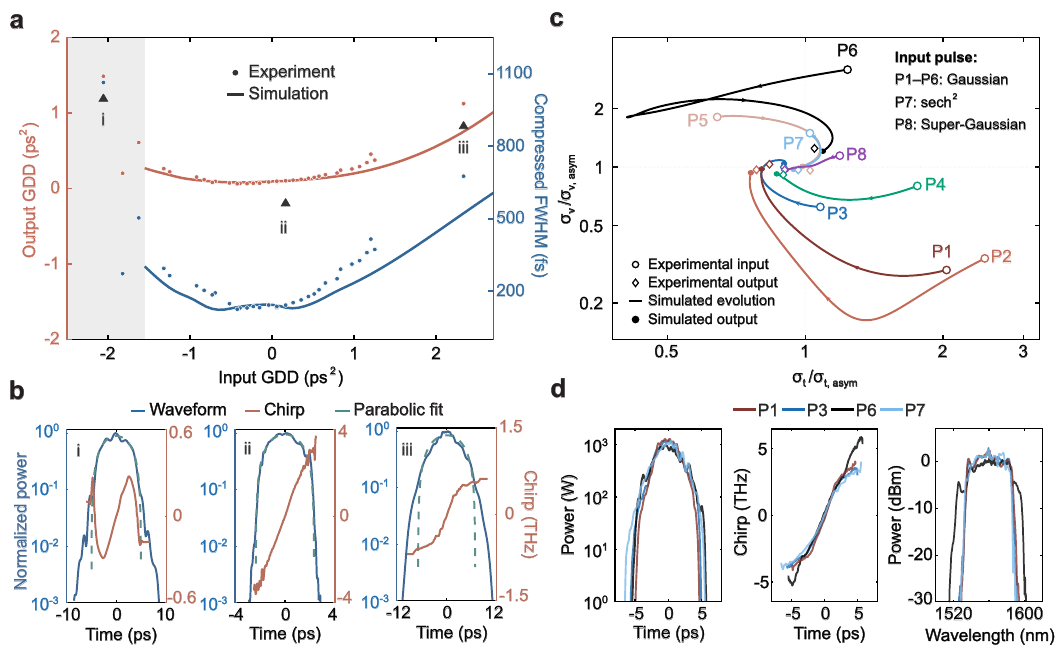}
    \caption{
        \textbf{Nonlinear attractor of self-similar amplifiers.}
        \textbf{a,} Output GDD (left axis) and pulse duration after GDD-only compression of the retrieved field (right axis) versus input GDD for Gaussian pulses injected into a 36-cm EDWA. Symbols and solid curves show experiment and simulation, respectively. In the gray region, a linear fit to the simulated temporal chirp gives $R^2<0.81$ and the simulated curves are omitted. Triangles mark pulses i--iii.
        \textbf{b,} Measured output temporal power (normalized) and chirp for pulses i--iii in \textbf{a}. Dashed curves show parabolic fits to the temporal power.
        \textbf{c,} Phase-space trajectories for input pulses P1--P8. The axes show the r.m.s. temporal and spectral widths, $\sigma_t$ and $\sigma_\nu$, normalized to those of a common asymptotic parabolic reference at the same propagation distance (Supplementary Information S4). Solid curves with arrows show the simulated evolution from the measured inputs (open circles) to the simulated outputs (filled circles). Diamonds mark the measured outputs.
        \textbf{d,} Measured output temporal power, chirp and spectra for input pulses P1, P3, P6 and P7 in \textbf{c}.
    }
    \label{fig3}
\end{figure*}

The nonlinear attractor nature of the similaritons allows different inputs to converge to a common output pulse.
We verify this property in a 36-cm EDWA, first by sweeping the GDD of one input pulse and then by comparing eight different input pulses.

In the GDD sweep, the input is a 6.68-pJ Gaussian pulse with a programmed bandwidth of 0.5~THz, and we select three representative pulses, i, ii and iii (Fig.~\ref{fig3}a,b, Supplementary Information S4).
For input GDDs from $-0.8$ to $+0.5~\mathrm{ps^2}$, with input durations of 0.8 to 2.8~ps, the output GDD remains within $0.06$--$0.15~\mathrm{ps^2}$ and GDD-only compression yields durations below 200~fs, more than four times shorter than the compressed input pulses.
The chirp slope of a similariton is set by the amplifier and not by the input pulse (Eq.~\ref{eq:similariton_phase}), so the output GDD should stay constant when the input GDD is varied.
The compressed duration varies only between 126 and 143~fs over the narrower input GDD interval from $-0.5$ to $+0.2~\mathrm{ps^2}$, with input durations of 0.8 to 1.6~ps, demonstrating tolerance to changes in the initial chirp.
Pulse ii lies in this interval, with an input GDD of $+0.17~\mathrm{ps^2}$ and an input duration of 1.0~ps.
Its output has the parabolic profile and linear chirp of a similariton (Fig.~\ref{fig3}b).
The GDD required for compression is thus set mainly by the amplifier and not by the input pulse.

At larger input GDD, the input duration increases to 5.1~ps at $-2.05~\mathrm{ps^2}$ for pulse i and to 7.6~ps at $+2.34~\mathrm{ps^2}$ for pulse iii.
The stretched input pulse has a lower peak power and does not reach the similariton within the 36-cm length, so the amplification is dominated by SPM~\cite{finotParabolicPulseEvolution2006,wang2026partial} (Supplementary Information S1).
For positively chirped inputs, the SPM-induced chirp adds to the input chirp, which keeps its sign but loses its linearity (pulse iii in Fig.~\ref{fig3}b).
For negatively chirped inputs, SPM opposes the input chirp and reverses it in the center of the pulse, whereas the edges keep their negative chirp (pulse i in Fig.~\ref{fig3}b).
Such a non-monotonic chirp leads to optical wave breaking under normal dispersion~\cite{andersonWaveBreakingNonlinearoptical1992}.

We then compare eight input pulses, P1--P8, with the same energy of 69~pJ but different durations, chirps, bandwidths and spectral shapes, including Gaussian, $\mathrm{sech}^2$ and super-Gaussian spectra (Fig.~\ref{fig3}c).
To reveal the attraction dynamics, we normalize the root-mean-square (r.m.s.) temporal and spectral widths to those of a common expected asymptotic parabolic-pulse solution at the same propagation distance.
The point $(1,1)$ therefore denotes agreement with both reference widths.
Despite distinct transient evolution, the simulated trajectories approach a common region around this point, where the measured output coordinates also cluster.

Pulse P6 approaches the similariton along a special route.
It has the broadest input spectrum, with an r.m.s. width of 1.24~THz, and a negative chirp.
The normal dispersion of the waveguide therefore first compresses the pulse in time, while SPM narrows the spectrum of the negatively chirped pulse~\cite{finotParabolicPulseEvolution2006}, which gives the turning point of the trajectory in Fig.~\ref{fig3}c.
The pulse then broadens in time and in frequency along a route similar to that of the other pulses.
After 36~cm its measured endpoint lies at $(1.05,1.25)$ and its spectrum keeps shoulders on both sides (Fig.~\ref{fig3}d).

The measured output fields provide complementary evidence of this attraction.
For pulses P1, P3, P6 and P7, the temporal power profiles and spectra overlap closely, with linear chirps over the central part of the pulse (Fig.~\ref{fig3}d).
This convergence of both widths and pulse profiles establishes similariton attraction in the integrated amplifier and explains its tolerance to diverse input pulses.

\section{Power and energy scaling of self-similar amplifiers}
\nocite{gordon2026hitran,damari2019lactose,diddamsOpticalClockBased2001,sidorenko2019gmn,carlson2019fewcycle}
\begin{figure*}[t]
    \centering
    \includegraphics[width=\linewidth]{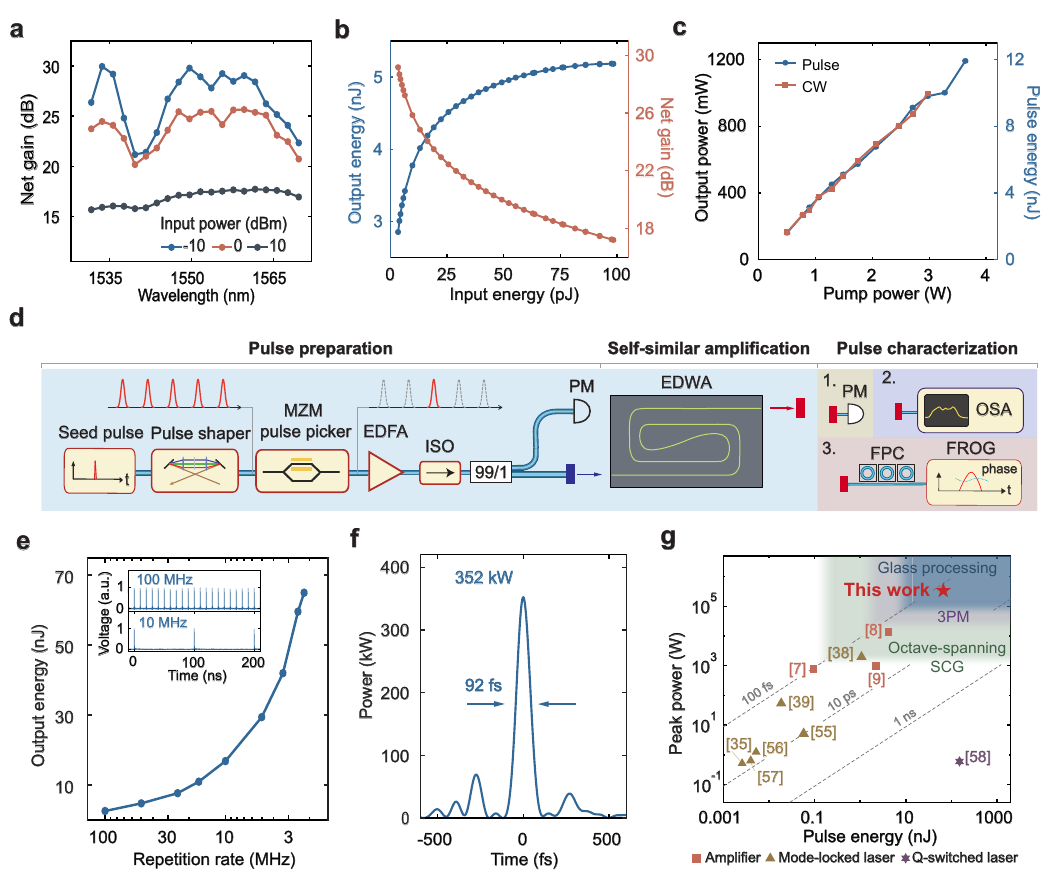}
    \caption{
        \textbf{Power and energy scaling of photonic integrated self-similar amplifiers.}
        \textbf{a,} CW net-gain spectra of a 36-cm EDWA. The input-power labels are measured before coupling.
        \textbf{b,} Output pulse energy and net gain versus input pulse energy at 100~MHz. Panels \textbf{a,b} use a total pump power of 1.02~W.
        \textbf{c,} Average output power versus launched pump power for 66.8-pJ input pulses at 100~MHz, with the pulse energy on the right axis, and for a CW input of the same average power.
        \textbf{d,} Experimental setup for pulse picking, amplification and characterization. MZM, Mach--Zehnder modulator; EDFA, erbium-doped fiber amplifier; ISO, isolator.
        \textbf{e,} Output pulse energy versus repetition rate. The inset shows oscilloscope traces of the pulse trains at 100 and 10~MHz.
        \textbf{f,} Waveform at 2.2~MHz with 65.0~nJ after GDD-only compression of the retrieved field, yielding a 92-fs main peak with a peak power of 352~kW.
        \textbf{g,} Peak power versus pulse energy of integrated pulsed amplifiers~\cite{gaafarFemtosecondPulseAmplification2024,zengIntegratedYtterbiumGain2026a,yangTitaniumSapphireoninsulatorIntegrated2024a}, mode-locked lasers~\cite{guoUltrafastModelockedLaser2023,qiuHighpulseenergyIntegratedModelocked2026,liFullyIntegratedDispersionmanaged2026,plant250MWMonolithicPassively2006,akbarHighpowerAlGaInAsModelocked2013,houMonolithicModelockedLaser2013} and Q-switched lasers~\cite{singhSiliconPhotonicsbasedHighenergy2024}, labeled by reference number. Dashed lines mark constant pulse duration. The red star is the compressed result in \textbf{f}. Shaded regions mark representative lower bounds of pulse energy and peak power for octave-spanning SCG~\cite{carlsonSelfreferencedFrequencyCombs2017,zhangLowenergyOctavespanningSupercontinuum2026}, three-photon microscopy (3PM)~\cite{ouzounovVivoThreephotonImaging2017,yildirimFunctionalImagingVisual2019,wangQuantitativeAnalysis1300nm2020} and glass processing~\cite{schafferMicromachiningBulkGlass2001,schafferMicromachiningUsingUltrashort2001}.
    }
    \label{fig4}
\end{figure*}

Realizing SPA in EDWAs offers a route to high pulse energy.
The EDWAs provide high gain and high output power~\cite{liuPhotonicIntegratedCircuit2022}, and the millisecond-long upper-state lifetime of erbium ions supports energy storage, giving a microjoule-level saturation energy.
By comparison, integrated Ti:sapphire amplifiers have a microsecond-level upper-state lifetime~\cite{yangTitaniumSapphireoninsulatorIntegrated2024a} and thus a saturation energy at the nanojoule level.
As a result, combining SPA with our EDWAs enables watt-class average output power, pulse energies of tens of nanojoules, and linear compression to sub-100-fs durations with peak powers of hundreds of kilowatts.

We first characterize the gain and energy scaling of the 36-cm EDWA at a fixed pump power of 1.02~W.
Continuous-wave (CW) measurements show up to 30.0~dB of net gain at an off-chip input power of $-10$~dBm (Fig.~\ref{fig4}a), corresponding to an average net gain coefficient of $0.83~\mathrm{dB\,cm^{-1}}$.
In the pulsed regime, an input energy of 3.45~pJ yields an output energy of 2.85~nJ, giving a net gain of 29.2~dB.
At higher input energies, the output saturates near 5.2~nJ (Fig.~\ref{fig4}b) with a conversion efficiency of 50\%, which is limited by the pump power.

To raise this limit and scale the average output power to the watt level, we replace one pump source with a 1480-nm laser rated at 5~W.
With 66.8-pJ input pulses, the average output power and pulse energy increase approximately linearly with the launched pump power (Fig.~\ref{fig4}c).
The maximum average output power reaches 1.19~W, corresponding to a pulse energy of 11.9~nJ at 100~MHz.
A CW input of the same average power gives a similar output power, which shows that the gain is saturated by the average power and not by the pulse energy.

Reducing the repetition rate from 100~MHz provides a complementary route to higher pulse energy by distributing the available average output among fewer pulses, as used in fiber amplifiers~\cite{charanFiberbasedTunableRepetition2018}.
The seed pulses are picked by a lithium niobate intensity modulator before amplification (Fig.~\ref{fig4}d, Methods).
The output pulse energy reaches 65.0~nJ at a repetition rate of 2.2~MHz with a pump power of 1.02~W (Fig.~\ref{fig4}e).
At the highest pulse energy, the output pulse has a peak power of 9.83~kW, corresponding to a peak intensity of up to $0.45~\mathrm{TW\,cm^{-2}}$.
A GDD of $-0.099~\mathrm{ps^2}$ compresses the retrieved pulse to a 92-fs main peak with a peak power of 352~kW, containing 50.6\% of the total pulse energy (Fig.~\ref{fig4}f).
This GDD corresponds to a group delay of only about 10~ps, more than two orders of magnitude below the nanosecond delays required for CPA.
At this energy the spectrum reaches the edge of the erbium gain band near 1510~nm, where the finite gain bandwidth distorts the phase of the pulse and causes the residual temporal structure (Supplementary Information S5).

By combining energy scaling with femtosecond compressibility, SPA expands the operating range of integrated ultrafast pulse sources.
The pulse energy and the compressed peak power exceed those of the integrated femtosecond sources in Fig.~\ref{fig4}g by more than an order of magnitude~\cite{zengIntegratedYtterbiumGain2026a}.
These capabilities open opportunities for octave-spanning SCG, multiphoton microscopy and ultrafast materials processing.

\section{An integrated master-oscillator power-amplifier system and its applications}

\begin{figure*}[t]
    \centering
    \includegraphics[width=\linewidth]{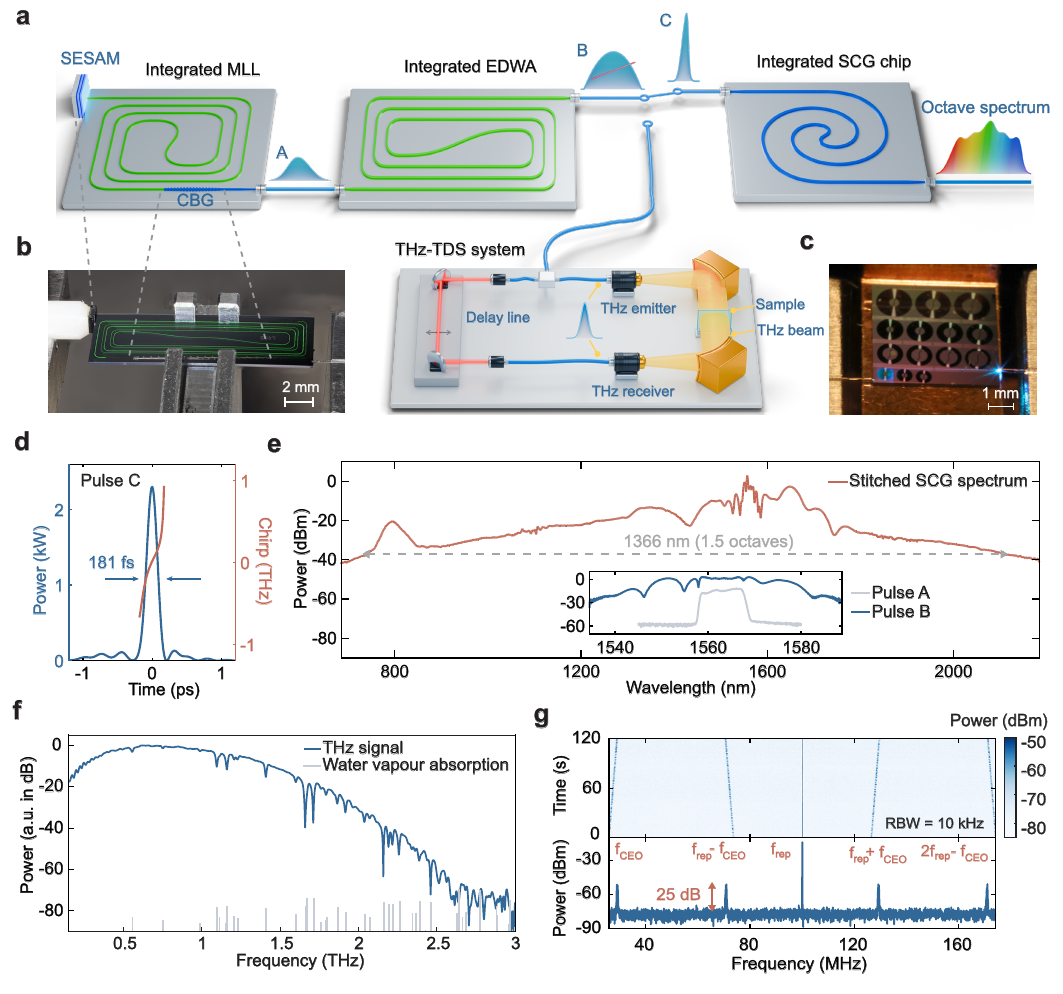}
    \caption{
        \textbf{Photonic integrated MOPAs for supercontinuum generation and terahertz spectroscopy, and $f$--$2f$ beat-note detection.}
        \textbf{a,} Schematic of the integrated MOPA system. Pulses from the EDW-MLL (A) are amplified in a 36-cm EDWA (B) and compressed in SMF (C) to drive SCG in a separate silicon nitride chip and the THz-TDS system. MLL, mode-locked laser; SESAM, semiconductor saturable absorber mirror; CBG, chirped Bragg grating.
        \textbf{b,c,} Photographs of the mounted EDW-MLL chip (\textbf{b}) and SCG chip (\textbf{c}).
        \textbf{d,} FROG-retrieved temporal power and chirp of the compressed pulse C, yielding a duration of 181~fs and a peak power of 2.3~kW.
        \textbf{e,} Measured supercontinuum spectrum spanning 740--2106~nm at the 40-dB level (1.5 octaves, dashed line), stitched at 1450~nm from two traces acquired with a 2-nm resolution bandwidth (RBW). The inset shows the spectra of the seed pulse A and the amplified pulse B.
        \textbf{f,} Terahertz power spectrum normalized to its maximum, with relative water-vapor line strengths from HITRAN shown as vertical sticks~\cite{gordon2026hitran}.
        \textbf{g,} Radio-frequency spectrum of the $f$--$2f$ beat notes obtained with a fiber mode-locked laser as the seed (bottom) and its spectrogram recorded over 120~s (top). The arrow marks an SNR of 25~dB at an RBW of 10~kHz. $f_{\mathrm{CEO}}$, carrier-envelope offset frequency; $f_{\mathrm{rep}}$, repetition rate.
    }
    \label{fig5}
\end{figure*}

Our EDWAs amplify not only the output pulses of fiber lasers but also those of integrated mode-locked lasers built on the same erbium-doped silicon nitride platform, forming an integrated MOPA (Fig.~\ref{fig5}a).
In this architecture the oscillator and the amplifier can be optimized separately, the oscillator for its repetition rate and noise and the amplifier for pulse energy and bandwidth.

The EDW-MLL (Fig.~\ref{fig5}b) follows the design of Li et al.~\cite{liFullyIntegratedDispersionmanaged2026}, with a semiconductor saturable absorber mirror that initiates mode locking.
It emits pulses at 513~MHz, with a measured off-chip energy of 6.8~pJ and average power of 3.5~mW (Supplementary Information S7).
Its 3.3-nm-wide spectrum supports an FTL pulse duration of 747~fs.
Dechirping in single-mode fiber (SMF) yields a pulse duration of 756~fs and a peak power of 7.4~W.

SPA in the 36-cm EDWA increases the off-chip energy of the EDW-MLL pulses to 519~pJ and the average power to 266~mW.
Subsequent compression in 4~m of SMF yields 181-fs pulses with a peak power of 2.3~kW (Fig.~\ref{fig5}d).
The compressed pulse duration approaches the 178-fs FTL.
Compared with the dechirped EDW-MLL pulse, the compressed pulse is 4.2 times shorter and its peak power is 310 times higher.

The amplified and compressed pulses provide the peak power to drive SCG in a separate silicon nitride chip, in a waveguide with a cross-section of $2.07~\mu\mathrm{m}\times0.70~\mu\mathrm{m}$ and relatively flat dispersion (Fig.~\ref{fig5}a,c).
The measured supercontinuum extends from 740 to 2106~nm, spanning 1.5 octaves at the 40-dB level (Fig.~\ref{fig5}e).
With amplification and compression, a low-energy integrated oscillator thus drives octave-spanning nonlinear wavelength conversion.

Beyond SCG, a separate MOPA system operating at 600~MHz serves as a source for THz-TDS.
The terahertz spectrum obtained by Fourier transformation of the measured waveform extends to 2.7~THz with a peak dynamic range of approximately 75~dB (Fig.~\ref{fig5}f).
It resolves absorption features consistent with atmospheric water-vapor transitions tabulated in HITRAN~\cite{gordon2026hitran}.
A lactose sample placed in the terahertz beam shows the characteristic absorption band of $\alpha$-lactose monohydrate near 0.53~THz~\cite{damari2019lactose} (Supplementary Information S7).
Together, these experiments establish the integrated laser--amplifier architecture as a versatile source for nonlinear wavelength conversion and terahertz spectroscopy.

With a low-noise fiber mode-locked laser as the seed, we detect the $f$--$2f$ beat note in a periodically poled lithium tantalate waveguide~\cite{okawachiChipbasedSelfreferencingUsing2020}, with an SNR of 25~dB at a resolution bandwidth of 10~kHz (Fig.~\ref{fig5}g, Supplementary Information S8).
It enables self-referencing that links the optical frequencies of a comb to a microwave reference and underlies optical clocks and frequency synthesis~\cite{diddamsOpticalClockBased2001}.
The detected beat note lays the foundation for self-referencing of integrated mode-locked lasers, a long-sought milestone for PICs~\cite{guoUltrafastModelockedLaser2023,qiuHighpulseenergyIntegratedModelocked2026}.

\section{Discussion and conclusions}
We report the first experimental demonstration of SPA in PICs, realized in EDWAs.
Instead of avoiding the strong Kerr nonlinearity of integrated waveguides, the amplifiers combine it with gain and normal dispersion to reshape weak seed pulses into linearly chirped parabolic pulses.
They deliver an average power of 1.19~W at 100~MHz and 65-nJ pulses at 2.2~MHz that are linearly compressible to a 92-fs main peak of 352~kW.
These values raise the pulse energy and peak power of integrated femtosecond sources by more than an order of magnitude, opening opportunities for nonlinear wavelength conversion~\cite{dudleySupercontinuumGenerationPhotonic2006,manzoniDesignCriteriaUltrafast2016}, multiphoton microscopy~\cite{zipfelNonlinearMagicMultiphoton2003,xuRecentAdvancesFibre2013} and ultrafast materials processing~\cite{sugiokaUltrafastLasersReliable2014}.
The tolerance to input pulse shape and chirp provides flexibility in the choice of seed source.
Combined with an integrated mode-locked laser on the same material platform, the amplifier drives octave-spanning SCG and THz-TDS, and with a fiber-laser seed we detect the $f$--$2f$ beat note.
Because the output is limited by the average power, the repetition rate sets the pulse energy.
The same amplifier thus serves two directions.
With pulse picking, it delivers pulses of tens of nanojoules at megahertz repetition rates.
Without pulse picking, it amplifies low-energy integrated mode-locked lasers at hundreds of megahertz to the level needed for octave-spanning SCG.

Shorter pulses and higher peak powers can be achieved by engineering the coupled evolution of the pulse and gain spectrum~\cite{sidorenko2019gmn,wang2026partial}.
Soliton compression in a subsequent waveguide stage provides access to the few-cycle regime~\cite{carlson2019fewcycle}.
Because SPA only requires gain, Kerr nonlinearity and normal dispersion, it can be extended to ytterbium- and thulium-doped alumina amplifiers near 1 and $1.8~\mu\mathrm{m}$, which face the same nonlinear pulse distortion~\cite{zengIntegratedYtterbiumGain2026a,gaafarFemtosecondPulseAmplification2024}.

The self-similar amplifier also paves the way to a fully integrated self-referenced frequency comb.
In such a system, an integrated mode-locked laser designed for low noise is amplified by SPA, and the amplified pulses drive SCG and second-harmonic generation on the same chip.
The similariton pulses need a group delay of only about 10~ps for compression, which an on-chip circulator-free chirped Bragg grating can provide~\cite{liLargeGroupDelay2023}.
Furthermore, the GDD of the similariton pulses is insensitive to the input pulse, so that the grating can be designed independently of the oscillator.
A second, thicker silicon nitride layer with anomalous dispersion can provide the SCG.
Alternatively, heterogeneously integrated lithium niobate or lithium tantalate can provide both the SCG and the frequency doubling in a single waveguide~\cite{okawachiChipbasedSelfreferencingUsing2020}.
The $f$--$2f$ beat note detected here with a fiber-laser seed is a first step in this direction.

SPA thus bridges low-energy on-chip lasers and high-energy femtosecond sources, and offers a scalable route to self-referenced frequency combs.

\clearpage
\section*{Methods}

\begin{footnotesize}

\noindent\textbf{Sample fabrication process}
A 200-nm-thick silicon nitride film was deposited by low-pressure chemical vapor deposition on a 4-inch silicon wafer with a $10~\mu\mathrm{m}$-thick silica layer grown by wet oxidation, followed by annealing at $1200\,^{\circ}\mathrm{C}$.
The waveguides were patterned by deep-ultraviolet stepper lithography and reactive ion etching (RIE) using CHF$_3$ and SF$_6$ gases.
A photoresist mask was then applied for selective erbium-ion implantation.
Implantation was performed at the Ion Beam Center of the Helmholtz-Zentrum Dresden-Rossendorf using a 500-keV wafer-scale implanter, with a total ion fluence of $4.0\times10^{15}~\mathrm{cm^{-2}}$.
After removal of the photoresist, the wafer was annealed at $1000\,^{\circ}\mathrm{C}$ for 1~h to activate the erbium ions and repair implantation damage.
A $3.1~\mu\mathrm{m}$-thick hydrogen-free SiO$_2$ cladding was deposited by inductively coupled plasma chemical vapor deposition, followed by annealing at $600\,^{\circ}\mathrm{C}$ for 1~h to further reduce the cladding loss.
Finally, the chips were singulated using lithography and deep RIE of SiO$_2$ and silicon.

At 1550~nm, the GVD of the waveguides is normal with $\beta_2=0.010~\mathrm{ps^2\,cm^{-1}}$, and the mode area of $2.2~\mu\mathrm{m}^2$ gives a Kerr coefficient of $\gamma=0.44~\mathrm{W^{-1}\,m^{-1}}$.
The erbium concentration in Fig.~\ref{fig1}h is the sum of three Gaussian profiles, one for each implantation energy, with depths and widths calculated with TRIM.
The mode profile is the permittivity-weighted intensity $\varepsilon_{\mathrm{r}}|E|^2$ of the fundamental TE mode, integrated over the waveguide width.
The overlap between this mode and the erbium concentration normalized to its peak is 30\%~\cite{liuPhotonicIntegratedCircuit2022}.
The background propagation loss is $0.037~\mathrm{dB\,cm^{-1}}$ and the erbium absorption peaks at $1.9~\mathrm{dB\,cm^{-1}}$ near 1535~nm.
The fiber-to-fiber insertion loss is 3.5~dB (Supplementary Information S9).

\noindent\textbf{Experimental setup}
The seed pulses come from a 100-MHz erbium-doped fiber mode-locked laser.
A programmable pulse shaper sets their spectrum and dispersion, and a fiber amplifier sets their energy (Fig.~\ref{fig2}a, Supplementary Information S3).
The EDWA (Fig.~\ref{fig2}b) is bidirectionally pumped at 1480~nm.
We retrieve the pulse intensity and phase using SHG-FROG after a 4.2-m output fiber link.
Temporal profiles are retrieved at the FROG measurement plane, with peak powers normalized to on-chip pulse energies.

In the pulse-picking experiment, the seed pulses are shaped to a narrowband Gaussian spectrum, picked by a lithium niobate intensity modulator and amplified by an erbium-doped fiber pre-amplifier to compensate for the loss of the modulator (Fig.~\ref{fig4}d).
Because of the much higher peak power, the output fiber link is shortened to 1.1~m.
We correct the pulse energies for the leakage through the modulator and for amplified spontaneous emission of the pre-amplifier and the EDWA.

\noindent\textbf{Data and code availability:}
The data and code supporting this work will be made available in a Zenodo repository upon publication.

\noindent\textbf{Acknowledgments:}
The samples were fabricated at the EPFL Center of MicroNanoTechnology and were implanted at the Ion Beam Center of the Helmholtz-Zentrum Dresden-Rossendorf.
We thank J. Riemensberger for designing and J. Liu and R. Ning Wang for fabricating the D78\_03 chip used for supercontinuum generation.
This work was supported by the European Research Council (ERC) under the Horizon Europe research and innovation programme (grant agreement No. 101167540, ATHENS), as well as the Air Force Office of Scientific Research under award No. FA9550-25-1-0259.

\noindent\textbf{Author contributions:}
X.Y. conceived the work.
X.Y., X.L. and Z.Q. performed the numerical simulations.
J.S. designed the EDWAs.
X.Y., Y.Z., Z.Q. and X.J. fabricated the D213 devices, and U.K. performed the ion implantation.
X.Y. performed the SPA experiments with help from Z.Q., X.L., G.L., Y.L. and S.V.
X.Y. and Z.Q. processed the data.
X.Y. and Z.Q. performed the pulse-picking experiments.
X.Y. performed the MOPA-SCG experiments.
X.L. and X.Y. performed the THz-TDS experiments.
X.Y. performed the $f$--$2f$ experiments with help from Z.L. and N.K.
X.Y. wrote the manuscript with help from X.L. and Z.Q.
T.J.K. supervised the work.

\noindent\textbf{Competing interests:}
T.J.K. is co-founder of EDWATEC SA, a company offering optical amplifiers on-chip.
The other authors declare no competing interests.

\par
\end{footnotesize}

\bibliographystyle{apsrev4-2-arxiv}
\bibliography{references,references_manual}

\end{document}